\pdfoutput=1
\documentclass[10pt,a4paper,twocolumn]{article}
\usepackage[T1]{fontenc}
\usepackage[utf8]{inputenc}
\usepackage{mathptmx}
\usepackage[scaled=0.82]{beramono}
\usepackage[a4paper,left=1.5cm,right=1.5cm,top=2.1cm,bottom=2.0cm,columnsep=0.65cm,headsep=0.5cm]{geometry}
\usepackage{graphicx}
\usepackage{booktabs,tabularx,array}
\usepackage{enumitem}
\usepackage[labelfont=bf,labelsep=period,font=small,skip=4pt]{caption}
\usepackage{titlesec}
\usepackage{fancyhdr}
\usepackage{microtype}
\usepackage{xurl}
\usepackage[colorlinks=true,linkcolor=black,citecolor=black,urlcolor=blue]{hyperref}

\fancypagestyle{plain}{\fancyhf{}\fancyhead[R]{\thepage}}

\renewcommand{\thesection}{\Roman{section}}
\renewcommand{\thesubsection}{\arabic{section}.\arabic{subsection}}
\titleformat{\section}[block]{\normalfont\normalsize\scshape\centering}{\thesection.}{0.5em}{}
\titleformat{\subsection}{\normalfont\normalsize\itshape\raggedright}{\thesubsection}{0.5em}{}
\titlespacing*{\section}{0pt}{9pt plus 2pt minus 2pt}{4pt}
\titlespacing*{\subsection}{0pt}{6pt plus 2pt minus 1pt}{2pt}

\setlist[itemize]{leftmargin=1.2em,itemsep=2pt,topsep=2pt,parsep=0pt}
\newcolumntype{Y}{>{\raggedright\arraybackslash}X}

\begin{document}
\twocolumn[{%
\begin{center}
{\fontsize{18}{22}\selectfont\bfseries SNUPI: Statistically-Validated, Non-Stationary Updating of Public Intelligence for Evidence-Based Indicator Decay\par}
\vspace{14pt}
\begin{tabular}{@{}c@{\hspace{3em}}c@{}}
{\normalsize\bfseries Ishwardeep Singh} & {\normalsize\bfseries Shreyansh Swami} \\[2pt]
{\footnotesize Independent Security Researcher} & {\footnotesize Norwegian University of Science and Technology} \\
{\footnotesize \href{mailto:ishwardeep.work@gmail.com}{ishwardeep.work@gmail.com}} & {\footnotesize \href{mailto:shreyans@stud.ntnu.no}{shreyans@stud.ntnu.no}} \\
\end{tabular}\par
\end{center}
\vspace{10pt}
}]
\thispagestyle{plain}

{\small\bfseries\itshape Abstract --- Threat intelligence platforms expire indicators of compromise with decay curves whose constants are set by hand or fitted once and never tested on later data. This paper presents SNUPI, an open framework that carries indicators from free public sources to STIX 2.1 with their provenance, an independence rule for corroboration and a decay that is estimated from observed outcomes and monitored for drift. It also gives a method for evaluating any decay score: read it as the probability that the indicator is still live and test its calibration on held-out and later-period public data, with still-live indicators treated as censored and the evaluation fixed in advance. Applied to malware URLs listed by abuse.ch URLhaus, the method shows that a hand-set decay has a calibration error of 0.49 to 0.60 in the first week, that the same functional form reaches 0.03 or less once its three constants are fitted, and that no curve fitted in spring survives to autumn, when the share of URLs alive after seven days rose from 9.5\% to 71\% as malware moved to code-hosting platforms. A stratified survival estimator refitted on the trailing 30 days keeps its calibration error at or below 0.052 in replays of both periods and flags drift; it refuses to predict where it lacks data, which in one replay left 76,185 predictions for a newly arrived population unanswered. Frozen each day before the outcomes it predicts existed, it reached a calibration error of 0.06 to 0.11 at one, three and seven days and a better Brier score than the hand-set decay at each; scored again three days later on more cohorts, it held at one, three and ten days, while at seven days its calibration error rose to 0.15 and its advantage over the hand-set decay was no longer significant. A plain average of recent outcomes per hosting group scores as well except when a new population arrives, so most of the gain comes from refitting and from separating hosting groups. In a corpus of 106,464 indicators only 33 are reported by independent sources. Lifetimes are measured for one indicator type; the paper also shows which other types free sources can and cannot support.\par}

\section{Introduction}

Indicators of compromise are useful for a limited time. A malware URL can be taken down, a domain can be suspended, an IP address can be reassigned to another host, and from then on the indicator produces only false alarms and fills blocklists. Consumers therefore expire indicators, and because feeds rarely provide information on when an indicator stops being valid, they do so by convention. Li et al. \cite{li2019} observe that ``it is up to the consumer to act on the age of indicators'' and adopt a 30-day validity period themselves. Platforms formalise the convention of expiring indicators by providing a decay score that decreases from a base value to zero over a configured lifetime.

The decay score used by MISP has a published form \cite{iklody2018} and a published fit to phishing URLs \cite{mokaddem2019}, evaluated on the data it was fitted to. No decay score known to the authors has been tested in the manner of a forecast, i.e. on indicators which it has not previously seen, and from a period subsequent to that in which the score was built. The question matters in practice: applied to the corpus used in this paper, a hand-set decay retires 75,257 of 106,464 indicators (70.7\%), yet nothing shows that the retired indicators are the dead ones.

This paper introduces SNUPI, an open framework for the collection, scoring, ageing and exporting of indicators from free public sources. Every statement the framework makes can be traced back to evidence. Central to SNUPI is the replacement of fixed decay curves with survival curves estimated from recent observations, declining to answer outside the support of the estimated curve, and checked against later outcomes. SNUPI also records the source of each indicator, counts only independent sources as corroboration, and writes an expiry into STIX 2.1 only when the data support it.

The paper contributes a framework that carries each indicator from a public source to STIX 2.1 with its provenance, an independence rule for corroboration, a lifetime-based decay and an auditable expiry (section 4). It also presents an evaluation method for testing the calibration of a decay score: read the score as the probability that the indicator is still live, test it on held-out and later-period public data, treat still-live indicators as censored, and fix the evaluation stages in advance (section 5). Applying the method to malware URLs yields three findings (section 6): a hand-set decay is far worse than a single base rate; the same functional form can be well calibrated within a period once its three constants are fitted to outcomes, whereas a published fitting recipe is biased towards short lifetimes; and no curve fitted once survives a five-month gap, because the hosting mix of the population changed. The framework's answer is a maintenance loop that refits on a trailing window, stratifies by hosting platform, refuses outside its support and flags drift, staying calibrated in replays of two periods where fixed curves fail and at most horizons of a short prospective run with predictions frozen in advance (sections 4.5, 4.6, 6.5 and 6.6). Finally, the paper maps what free sources support for other indicator types and measures how rare genuine corroboration is in open sources (sections 7 and 8).

The lifetime evidence is based on one indicator type from one source: malware distribution URLs listed by abuse.ch URLhaus, where ``alive'' means that URLhaus's checker saw the URL online. All results are stated with an indication of whether the evaluation was fixed in advance; section 2 defines the labels used for this, and section 9 sets out the limits. Section 3 reviews related work, and section 10 discusses improvements, impact and use in practice and in research.

\section{Terms and evidence labels}

An \emph{indicator} is a value (URL, domain, hostname, IP address, file hash, CVE identifier) that a source reports as associated with malicious activity. Its \emph{lifetime} is the time from listing to the last moment it was observed live, and an indicator still live when observation ends is \emph{censored}. A \emph{decay score} is a number between 0 and 1 that falls with the indicator's age. A score is \emph{calibrated} if, among indicators given a score of p at a certain age, a share p is still live at that age.

Each result in this paper carries one of five labels, which say how much weight it can bear.

{\footnotesize\setlength{\tabcolsep}{4pt}
\noindent \begin{tabularx}{\columnwidth}{@{}lY@{}}
\toprule
\textbf{Label} & \textbf{Meaning} \\
\midrule
Locked & Data split, predictors, metrics and parameters were written down before the run, and the stage was run once. \\
Exploratory & Designed after earlier results were known. Reported in full, but not a confirmation. \\
Retrospective & A procedure replayed over past data, using at each point only what was available then. \\
Prospective & Predictions frozen and recorded before their outcomes existed, then scored under rules declared in advance. \\
Probe & A small sample queried once, to learn whether a source is useful. \\
\bottomrule
\end{tabularx}\par}

\section{Background and related work}

Prior work on indicator decay falls into two main categories. In the first, decay is modelled with a simple function of time, a lifetime and some shape parameters, set by hand or fitted to past data. Iklody et al. \cite{iklody2018} define the decay score used in MISP, a base score multiplied by $1-(t/\tau)^{1/\delta}$, and leave its parameters to be set from a statistical analysis or by the user. Mokaddem et al. \cite{mokaddem2019} set them from data: on 583,783 phishing URLs with sightings they take $\tau$ = 120 hours, because about 90\% of first-week end-times fall within five days, and $\delta$ = 1.3. They treat long-lived URLs as outliers and evaluate by simulation on the dataset the parameters came from, reporting that nearly 60\% of entries were removed correctly and 40\% prematurely. Ermerins and van Noort \cite{ermerins2020} combine the same decay, with hand-set parameters, with feed characteristics into an IP score and demonstrate it on four addresses. A recent white paper \cite{jakusz2025} scales $\tau$ by a per-actor factor derived from the lifetimes of a few dozen domains and hashes, measured from commercial DNS history and malware-repository submission times; it reports no evaluation and names validation as future work. In all of these the parameters are fitted or chosen, and none tests the resulting score on data it was not fitted to, which is the test this paper carries out.

In the second category, decay is treated as a cost decision. Tostes et al. \cite{tostes2023} choose a time-to-live per indicator by minimising the cost of monitoring plus the cost of misses, using sightings of 5,789 indicators in one large organisation's security operations centre. They also apply the Kaplan-Meier estimator, to the time from an indicator's creation to its first sighting, treating the roughly 10\% of indicators created before their trace began as censored, and use the adjusted distribution to reassess the best time-to-live; the event in that analysis is a first sighting, not the end of an indicator's life. Their data are private and they do not test a decay function against outcomes. The approach is complementary to SNUPI: a survival curve such as the one SNUPI estimates is exactly the input their cost model needs.

Past studies on whether indicators outlive their publication have relied on private data. Bouwman et al. \cite{bouwman2025} match commercial indicators to sightings on government networks and find that for 81\% of indicators that caused sightings the attacker had already stopped using the resource at publication. Griffioen et al. \cite{griffioen2020} find, from an operator's traffic data, that hosts are active for 21 days on average before a feed lists them and that activity towards listed hosts typically ends some 20 to 60 days after listing. Lee et al. \cite{lee2025} crawl 286,237 phishing URLs from the APWG feed every 30 minutes for five months and report a mean lifespan of 54 hours and a median of 5.46 hours, with DNS resolution failure the most common cause of takedown (67\%); the study describes lifetimes and their causes and does not test a predicted lifetime against later outcomes. The same pattern is visible in public data: 47.1\% of URLhaus URLs are not seen online after the moment they are listed (section 6.1).

On feed quality and overlap, Li et al. \cite{li2019} compare 47 IP feeds and 8 hash feeds and note that a feed ``does not indicate when an indicator will expire, so it is up to the consumer to act on the age of indicators''. Bouwman et al. \cite{bouwman2020} find an overlap of 2.5\% to 4.0\% between two commercial vendors for the same 22 actors. Griffioen et al. \cite{griffioen2020} find that 6.2\% of 1.38 million indicators appear on a second open feed and caution that reuse may inflate apparent corroboration. Galloway et al. \cite{galloway2026} trace watermarked indicators through 30 vendors and find that a few vendors redistribute most of what is shared, that blocking by filtering resolvers often follows within a day and that registrar suspension takes 8 to 11 days. Section 7 adds an indicator-level check of whether overlap is independent, and section 8 uses a filtering resolver as a signal in the way their probe does.

On attribution from behaviour, Saha et al. \cite{saha2026} show that only 52 of the groups in ATT\&CK (34.2\%) have any technique specific to them. For this reason SNUPI takes attribution only from a source's explicit statement and treats technique similarity as advice.

No earlier work found by the literature search tests an indicator-decay score as a probability on held-out and later-period data with calibration metrics, treats still-live indicators as censored when doing so, or does this on a public dataset that anyone can download again.

\section{The SNUPI framework}

SNUPI acquires indicators of compromise from free public sources and produces a STIX 2.1 \cite{oasis2021} bundle in which every indicator carries its provenance, a confidence score, a decayed score and, where the data support one, an expiry time. Figure 1 shows the pipeline: indicators pass down the left lane through acquisition, normalisation, the independence rule and the confidence score, then up the right lane through the lifetime decay, report clustering and export, while the calibration monitor below the decay stage receives each frozen curve and returns a drift flag. Only the acquisition stage touches the network; every later stage runs from a stored snapshot with a fixed reference time, so a run can be repeated exactly. Sources are declared in one registry and parameters in one file, whose hash is recorded with every result. Every derived statement (a corroboration count, a relation between reports, an expiry) keeps a pointer to the evidence behind it, and where the evidence is missing the statement is not made.

\begin{figure}[t]
\centering
\includegraphics[width=\columnwidth]{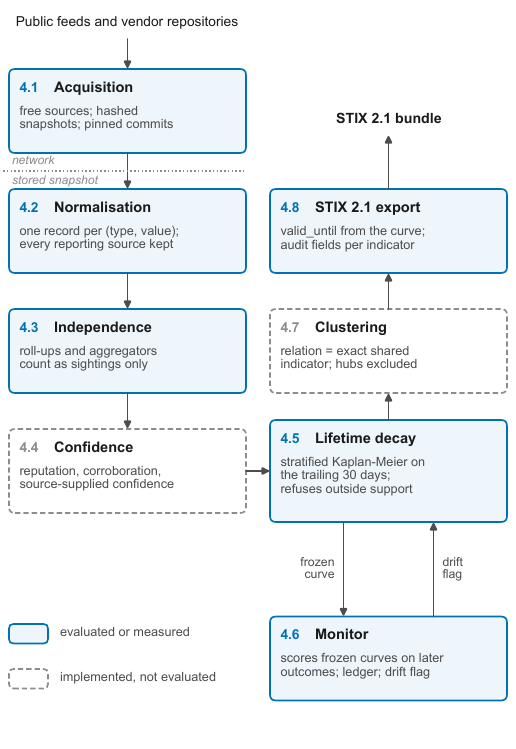}
\caption{The SNUPI framework. Only acquisition touches the network; every later stage runs from a stored snapshot. Numbers refer to the subsections that describe each stage. Solid boxes are evaluated or measured in this paper; dashed boxes are implemented but not evaluated.}
\end{figure}

\subsection{Acquisition}

All sources are free of charge; two (abuse.ch and AlienVault OTX) require a free account key. The corpus used in this paper combines two public MISP feeds (CIRCL OSINT and Botvrij), the indicator repositories of ESET, Palo Alto Networks Unit 42 and Volexity, AlienVault OTX pulses, the abuse.ch services URLhaus, MalwareBazaar and Feodo Tracker, the Wiz cloud threat STIX feed and the Signature-Base indicator lists. Vendor repositories are read at a pinned commit, and URLhaus database dumps are stored with their SHA-256 hash. One run over these sources produced 109,408 raw indicators and 106,464 after deduplication.

\subsection{Normalisation and provenance}

Values are canonicalised (refanged, lower-cased, URL-normalised) and stored once per (type, value) pair. The record keeps every source that reported it, the report it came from, the reported date and the basis of that date. If a date is not reported by a source it is marked unknown; the time of download is never used as a first-seen time. The basis matters because sources differ: Unit 42 and Volexity date nearly every indicator through the report's file or folder name, whereas for ESET 78\% of indicators (14,045 of 18,047) can only be dated by the day their section was first committed to the repository. Indicators with no date at all (9,050, all from Signature-Base) are kept but are not decayed.

\subsection{Independence rule}

Counting sources is only meaningful when the sources are independent. SNUPI groups sources into families (a vendor's blog and its repository count as one family) and counts families, not feeds. It also separates original reports from collections. A MISP event that is a daily blocklist roll-up, or a repository flagged as an aggregator, contributes sightings but does not enter the independent provenance chain and never creates a relation between reports. Section 7 shows the effect: without the rule the corpus appears to hold ten times more corroborated indicators than it does.

\subsection{Confidence score}

The composite confidence score is a weighted sum of source reputation (0.60), corroboration by independent source families (0.20) and the confidence declared by the source itself (0.20). An indicator seen in only one family receives no corroboration credit. The weights are declared in the parameter file. The score is implemented as described and is not evaluated further in this paper.

\subsection{Lifetime-based decay}

The decay stage answers one question: given the indicator's age, how likely is it still live? Existing threat intelligence platforms answer with a fixed curve. MISP's model \cite{iklody2018} is

\[ \mathrm{score}(t) \;=\; c_0 \cdot \max\!\bigl(0,\; 1-(t/\tau)^{1/\delta}\bigr) \]

with a base score $c_0$, a lifetime $\tau$ at which the score reaches zero and a shape $\delta$. SNUPI replaces the fixed curve, where outcome data exist, with an empirical survival curve that is re-estimated from recent data:

\begin{itemize}
\item The \emph{estimator} is a Kaplan-Meier curve \cite{kaplan1958} over the URLs added to URLhaus in the 30 days before the latest dump, with URLs still online treated as censored.
\item The \emph{strata} are two: one curve for URLs hosted on code-hosting platforms (github.com, raw.githubusercontent.com, gitlab.com, bitbucket.org) and one for all other URLs.
\item A \emph{refusal} is recorded when a stratum has fewer than 500 URLs in the window, in which case it is not fitted, or when a prediction would lie beyond the follow-up the window supports.
\item The \emph{score} of a URLhaus URL inside the estimator's support is the composite score multiplied by P(alive at its age), and the record is labelled \texttt{empirical\_km}.
\item \emph{All other indicators} that have no outcome data (other sources' URLs, domains, IP addresses, e-mail addresses) keep the fixed curve and are labelled \texttt{coded\_unvalidated}, so a consumer can tell an evidence-based score from a convention. File hashes and technique identifiers are not decayed.
\end{itemize}

Each fitted estimator is stored with a fingerprint of its curves, and a model file whose fingerprint does not match is rejected at load time.

\subsection{Calibration monitor}

Each fitted estimator eventually goes stale (section 6.4). The calibration monitor scores a frozen estimator against the outcomes of URLs added after its fit time and raises a drift flag when the mean predicted alive rate differs from the observed alive rate by more than 0.10 at any horizon. For prospective use, each new daily dump is fitted on its own data and the estimator is written to an append-only ledger with the dump's hash, the fingerprint of its curves and the freeze time. The estimator predicts only URLs added after its own dump and before the next frozen dump, so cohorts never overlap, and scoring re-derives each estimator from its snapshot and aborts if the fingerprint differs from the ledger.

\subsection{Report clustering}

A report cluster corresponds to one source report: the source published these indicators together, which is a fact, not an inference. Two reports are related when they share at least one exact indicator. Indicators that appear in more than five reports, non-global IP addresses and hashes of the empty file are excluded as evidence for linking. Attribution is taken only from an explicit statement by the source and is resolved through an actor-alias table; names that belong to more than one actor are left unresolved. Linked reports that name different actors are flagged as a conflict and never merged. No similarity score is used to form clusters, relations or attributions. On the full corpus this gives 1,601 report clusters and 176 relations, 15 of them between different source families; the clustering is not validated against ground truth.

\subsection{STIX 2.1 export}

Object identifiers are derived from content, so exporting the same corpus twice produces identical identifiers for every object. For an in-scope URL, \texttt{valid\_until} is the first-seen time plus the age at which P(alive) first falls below 0.5. When the curve never falls below 0.5, no \texttt{valid\_until} is written; the framework does not substitute a conventional value. A custom property records the decay basis, the stratum, the age, P(alive), the expiry and the estimator's fingerprint and fit date, so each expiry can be audited independently. The bundle and its objects parse with the STIX 2.1 reference library; SNUPI's own fields use the \texttt{x\_} prefix that the standard reserves for custom properties.

\section{Evaluation method}

\subsection{Reading a decay score as a probability}

A decay score between 0 and 1 that is used to expire indicators makes an implicit claim: of the indicators scored 0.6 at seven days, approximately 60\% should still be live at seven days. That claim can be tested wherever an outcome is observed. This paper tests it on malware distribution URLs listed by abuse.ch URLhaus, which re-checks each listed URL and records the last moment it was seen online.

\subsection{Outcome, censoring and horizons}

A URL's lifetime is the time from its listing to the last moment URLhaus saw it online. A URL still online at the dump's reference time is censored; its lifetime is at least its current age. ``Alive at h days'' means the URL was still seen online h days after listing. A URL is evaluated at a horizon only if its outcome at that horizon is known at the reference time. The horizons (1, 3, 7, 10, 15 and 30 days) were fixed before any model was fitted. Throughout, ``alive'' refers to URLhaus's observation that the URL responded, not a statement that it was still malicious.

\subsection{Data}

URLhaus publishes a database dump that retains offline URLs for 90 days. Two dumps are used, each stored with its hash:

{\footnotesize\setlength{\tabcolsep}{4pt}
\noindent \begin{tabularx}{\columnwidth}{@{}llYl@{}}
\toprule
\textbf{Dump} & \textbf{Reference time} & \textbf{Cohort} & \textbf{URLs} \\
\midrule
Spring & 2026-06-17 & added 20 March to 17 June 2026 & 66,016 \\
Autumn & 2026-11-11 & added 14 August to 11 November 2026 & 159,232 \\
\bottomrule
\end{tabularx}\par}

Each cohort starts on the first day for which the dump still holds offline URLs, so short-lived URLs are not missing from it.

\subsection{Stages}

{\footnotesize\setlength{\tabcolsep}{4pt}
\noindent \begin{tabularx}{\columnwidth}{@{}lYll@{}}
\toprule
\textbf{Stage} & \textbf{Train} & \textbf{Evaluate} & \textbf{Status} \\
\midrule
Development & 20 March to 17 April & 17 April to 4 May & used while building \\
Test & 20 March to 4 May (37,717 URLs) & 4 May to 17 June & \textbf{locked}, run once \\
Out of time & whole spring cohort & whole autumn cohort & \textbf{locked}, run once \\
\bottomrule
\end{tabularx}\par}

Training uses only outcomes observable at the split time. For a locked stage, the split, the predictors, the metrics and the parameters are written to the parameter file before the stage is run; a lock file prevents a second run; and the stage was run once. Analyses designed after the locked results were known are labelled \textbf{exploratory}. The estimator of section 4.5 is tested by replaying it over past dumps and is labelled \textbf{retrospective} (section 6.5). It is also run forward: from 12 November 2026 each daily dump is fitted and frozen before the URLs it predicts have outcomes (section 4.6), and those results are labelled \textbf{prospective} (section 6.6).

\subsection{Predictors}

\begin{itemize}
\item The \emph{base rate} is one number per horizon, the training alive rate.
\item The \emph{hand-set decay} is MISP's form with $c_0$ = 0.8, $\tau$ = 14 d, $\delta$ = 0.5, constants chosen without outcome data.
\item The \emph{published recipe} is the procedure of Mokaddem et al. \cite{mokaddem2019} applied to the training rows: $\tau$ is the 90th percentile of end-times within the first week and $\delta$ is set from their median.
\item The \emph{fitted form} is MISP's form with $c_0$, $\tau$ and $\delta$ fitted to the six training alive rates.
\item The \emph{structure model} is a logistic regression on features of the URL string and its reporter.
\item The \emph{stratified estimator} is the one described in section 4.5.
\end{itemize}

\subsection{Metrics and uncertainty}

The metrics are the Brier score \cite{brier1950}, the expected calibration error (ECE) \cite{naeini2015} over ten equal-frequency bins in which identical predictions always share a bin, and the area under the ROC curve where a predictor ranks. Differences between predictors are paired, and intervals are 95\% percentile intervals from 1,000 bootstrap resamples that resample hosts, not URLs, because URLs on one host are not independent.

\subsection{Reproducibility}

The three stages were re-run from the frozen inputs and reproduced every stored metric, interval and reliability bin exactly. The code has 186 unit tests, including hand-computed checks of the estimator and the monitor and tests that the estimator cannot see data after its fit time.

\section{Results}

\subsection{Malware URLs are short-lived, and lifetime depends on context}

Of the 37,717 URLs in the training period, 47.1\% were not seen online after the moment they were reported: 40.2\% were online at report time and offline at the next check, while 6.9\% were never seen online at all. Among URLs that went offline, half did so within 1.8 hours and 90\% within 4.9 days. Table 1 gives the Kaplan-Meier share still alive at each horizon, and Figure 2 plots survival by host type.

\begin{table}[t]
\centering\footnotesize\setlength{\tabcolsep}{4pt}
\caption{Share of URLs still alive after listing (training period, n = 37,717).}
\begin{tabular}{@{}lcccccc@{}}
\toprule
\textbf{Days after listing} & \textbf{1} & \textbf{3} & \textbf{7} & \textbf{10} & \textbf{15} & \textbf{30} \\
\midrule
Still alive & 31.6\% & 15.9\% & 9.6\% & 8.2\% & 6.7\% & 4.2\% \\
\bottomrule
\end{tabular}
\end{table}

Lifetime varies strongly with context. After one day, 0.35\% of ClearFake URLs are still alive against 59.1\% of Mirai URLs. On bare IP addresses, URLs outlive URLs on domains at first (47.0\% against 12.4\% at one day), but the IP curve falls faster and crosses below the domain curve between 10 and 15 days, ending at 2.6\% against 6.1\% at 30 days (Figure 2). A single curve for all URLs therefore hides populations that behave differently, which is why the estimator is stratified and refit.

\begin{figure}[t]
\centering
\includegraphics[width=\columnwidth]{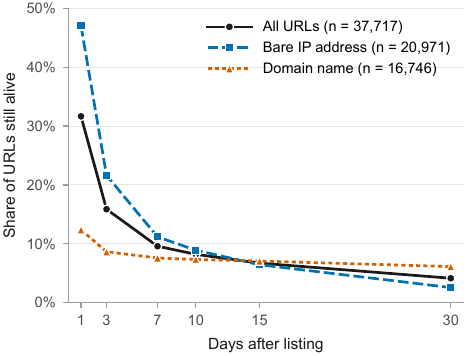}
\caption{Share of URLs still alive after listing, overall and by host type (Kaplan-Meier estimates at the six horizons, training period). URLs on a bare IP address start higher and fall below URLs on a domain name between 10 and 15 days.}
\end{figure}

\subsection{A hand-set decay is far worse than a base rate (locked test)}

On the locked test period (27,727 URLs evaluated at one day, 11.6 thousand at 30 days) the hand-set decay has a calibration error of 0.49, 0.60, 0.51 and 0.32 at 1, 3, 7 and 10 days. Its Brier score is worse than that of a single base rate by 0.24, 0.36, 0.26 and 0.10 at those horizons, with every 95\% interval excluding zero. It keeps a score of 0.60 at seven days when fewer than one URL in ten is still alive. At 15 and 30 days its error is small only because both the score and the alive rate are near zero. Figure 3 in section 6.3 shows the curve against the observed shares.

The structure model does not rescue the comparison. Its ranking is moderate (AUC 0.66 to 0.77 at 1 to 15 days), its calibration error (0.079, 0.048, 0.040 at 1, 3 and 7 days) is higher than the base rate's (0.014, 0.011, 0.002), and its Brier gain over the base rate is not distinguishable from zero at any horizon from 1 to 15 days. Knowing the URL's structure does not produce a better-calibrated lifetime than knowing the period's base rate.

\subsection{The functional form is adequate once its constants are fitted (exploratory)}

The failure in section 6.2 could lie in MISP's functional form or in its constants. To separate these, the three constants were fitted to the six training alive rates and evaluated on the same locked test period. This analysis was designed after the locked results were known and is therefore exploratory.

\begin{table}[t]
\centering\footnotesize\setlength{\tabcolsep}{4pt}
\caption{Calibration error (ECE) on the locked test period. Hand-set decay: $c_0$ 0.8, $\tau$ 14 d, $\delta$ 0.5; published recipe: $\tau$ 2.37 d, $\delta$ 1.22; fitted form: $c_0$ 1.0, $\tau$ 19.3 d, $\delta$ 8.77.}
\begin{tabular}{@{}lcccccc@{}}
\toprule
\textbf{Predictor} & \textbf{1 d} & \textbf{3 d} & \textbf{7 d} & \textbf{10 d} & \textbf{15 d} & \textbf{30 d} \\
\midrule
Hand-set decay & 0.493 & 0.597 & 0.505 & 0.317 & 0.046 & 0.017 \\
Published recipe & 0.203 & 0.167 & 0.095 & 0.075 & 0.046 & 0.017 \\
Fitted form & 0.016 & 0.025 & 0.015 & 0.002 & 0.017 & 0.017 \\
Base rate & 0.014 & 0.011 & 0.002 & 0.005 & 0.008 & 0.025 \\
\bottomrule
\end{tabular}
\end{table}

The fitted form is within 0.02 of the base rate at every horizon, and its Brier score is not distinguishable from the base rate's at any horizon; within one period the limit lies in the constants, not in the form. Figure 3 shows the three curves against the observed shares: the fitted form lies close to the observed point at every horizon, the hand-set decay stays above 0.75 for the first three days and reaches zero only at 14 days, and the published recipe falls to zero before day three.

\begin{figure}[t]
\centering
\includegraphics[width=\columnwidth]{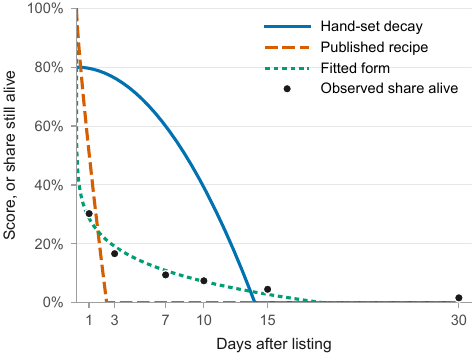}
\caption{Three parameterisations of the MISP decay form against the share of URLs observed alive in the locked test period. The vertical distance between a curve and a point is that predictor's calibration error at that horizon (Table 2). The hand-set comparison is locked; the published recipe and the fitted form are exploratory.}
\end{figure}

The published recipe behaves differently, because it uses only URLs that have already gone offline and only end-times falling inside the first week. On URLhaus, 52.6\% of those end-times are zero, and the recipe yields a lifetime $\tau$ of 2.37 days. The resulting curve predicts that no URL is alive from three days on, while 16.7\% are in fact alive at three days and 9.5\% at seven. Its Brier score is worse than the base rate's at 1 to 15 days with intervals excluding zero. The cause is structural: a procedure that discards long-lived and still-online indicators must underestimate lifetime. This result tests the published procedure on different data (malware URLs, without the sightings term that URLhaus does not provide), not the constants its authors reported for phishing URLs.

\subsection{No curve fitted once survives five months}

The locked out-of-time stage trains on the whole spring cohort and evaluates on the autumn cohort. Every predictor fitted on spring data fails (Table 3). The alive rate at 1, 3, 7, 10 and 15 days rose from 31\%, 16\%, 9.5\%, 7.9\% and 6.0\% in spring to 82\%, 76\%, 71\%, 70\% and 70\% in autumn.

\begin{table}[t]
\centering\footnotesize\setlength{\tabcolsep}{4pt}
\caption{Calibration error (ECE) on the autumn cohort for predictors fitted on spring data. The first two rows are locked; rows marked $^{\dagger}$ are exploratory.}
\begin{tabular}{@{}lcccccc@{}}
\toprule
\textbf{Predictor} & \textbf{1 d} & \textbf{3 d} & \textbf{7 d} & \textbf{10 d} & \textbf{15 d} & \textbf{30 d} \\
\midrule
Base rate & 0.511 & 0.598 & 0.610 & 0.621 & 0.638 & 0.282 \\
Hand-set decay & 0.025 & 0.003 & 0.106 & 0.308 & 0.698 & 0.318 \\
Fitted form $^{\dagger}$ & 0.537 & 0.568 & 0.592 & 0.621 & 0.661 & 0.318 \\
Per stratum $^{\dagger}$ & 0.276 & 0.290 & 0.297 & 0.324 & 0.362 & 0.180 \\
\bottomrule
\end{tabular}
\end{table}

The hand-set decay's low error at one and three days is a coincidence, not skill: its fixed predictions of 0.80 and 0.76 happen to sit near the autumn alive rates of 82\% and 76\%. Where the alive rate stays high, the same curve collapses: at 15 days it predicts zero for a population of which 70\% is alive. The structure model fares no better (calibration error 0.28 to 0.49 at 1 to 15 days).

The population had changed. At the one-day horizon, URLs on code-hosting platforms are 1.0\% of the test-period rows (291 of 27,727) and 71.4\% of the autumn rows (112,947 of 158,117). Their alive rate in autumn is 97.7\% at one day and 92.4\% at seven, against 43.1\% and 11.7\% for all other URLs (Figure 4). One reporter, absent from the spring cohort, contributed 59.8\% of the autumn URLs (95,182), almost all of them release and raw-file links on one platform, with 88.3\% still online. With that reporter and the platform-hosted URLs set aside, the remaining 45,707 autumn URLs have alive rates of 43\%, 24\%, 12\%, 9\%, 7\% and 3.4\% at the six horizons, close to the spring rates (31\%, 16\%, 9.5\%, 7.9\%, 6.0\%, 3.6\%), indicating that ordinary hosts drifted little and that a new population arrived.

\begin{figure}[t]
\centering
\includegraphics[width=\columnwidth]{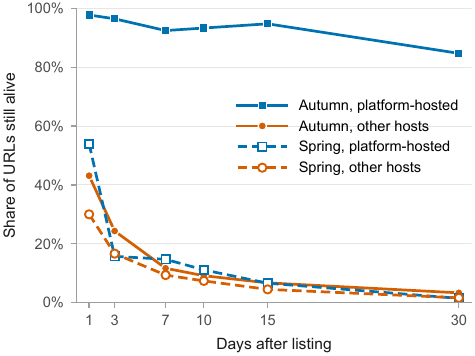}
\caption{Share of URLs still alive by hosting stratum, spring test period and autumn cohort. Platform-hosted URLs are 291 of 27,727 spring rows and 112,947 of 158,117 autumn rows at one day. For other hosts the two periods differ by 0.13 at one day and by at most 0.03 from seven days on; the platform curve moves from the short-lived group to above 84\% at every horizon.}
\end{figure}

Fitting one curve per stratum halves the out-of-time error but does not remove it, because the platform stratum itself changed: fitted on spring data it predicts 65.5\% alive at one day where 97.7\% were observed. Stratification is therefore necessary without being sufficient. Constants fitted once go wrong when the hosting mix shifts, so a deployed decay needs to be refitted on recent data and checked for drift.

\subsection{A refit, stratified estimator stays calibrated (retrospective)}

The estimator of section 4.5 was replayed over each dump. At eight weekly origins it was fitted using only information available at that origin, predicted the URLs added in the following week and was scored once their outcomes were known, making the evidence retrospective. The strata were chosen after inspecting the autumn data, so the spring replay is the cleaner test and the autumn replay is supporting only.

\begin{table}[t]
\centering\footnotesize\setlength{\tabcolsep}{4pt}
\caption{Calibration error (ECE) of the estimator and two baselines in two replays. Rows marked $^\dagger$ are exploratory.}
\begin{tabular}{@{}lccccc@{}}
\toprule
\textbf{Replay, predictor} & \textbf{1 d} & \textbf{3 d} & \textbf{7 d} & \textbf{10 d} & \textbf{15 d} \\
\midrule
Spring, estimator & 0.052 & 0.035 & 0.026 & 0.025 & 0.022 \\
Spring, hand-set & 0.47 & 0.58 & 0.49 & 0.30 & 0.065 \\
Spring, recent average$^\dagger$ & 0.053 & 0.034 & 0.026 & 0.025 & 0.018 \\
Autumn, estimator & 0.025 & 0.036 & 0.050 & 0.041 & 0.021 \\
Autumn, hand-set & 0.047 & 0.023 & 0.134 & 0.343 & 0.746 \\
Autumn, recent average$^\dagger$ & 0.025 & 0.032 & 0.048 & 0.035 & 0.479 \\
\bottomrule
\end{tabular}
\end{table}

In the spring replay (32 to 39 thousand scored URLs per horizon) the estimator's Brier score is better than the hand-set decay's at every horizon with intervals excluding zero, from $-$0.227 [$-$0.252, $-$0.206] at one day to $-$0.009 [$-$0.022, $-$0.0005] at 15 days. Against the same estimator without strata the difference is about $-$0.005 with intervals that include zero. In spring, therefore, the gain comes from refitting on recent data, not from stratifying; the platform stratum held only 793 scored URLs. In the autumn replay, where platform-hosted URLs dominate, stratifying matters: the unstratified estimator's calibration error is 0.158 to 0.322, and the stratified estimator's Brier score is better by 0.063 [0.051, 0.096] at one day and 0.161 [0.051, 0.201] at 15 days.

Table 4 contains one case where the hand-set decay has the lower calibration error: three days in autumn, 0.023 against the estimator's 0.036. The hand-set curve gives every URL the same prediction, 0.763 at three days, and in autumn that constant happened to lie near the alive share of the whole cohort, 0.787, which is all that the calibration error of a single-valued predictor measures. It lay far from both groups that make up the cohort, since 24.5\% of URLs on ordinary hosts and 96.3\% of platform-hosted URLs were alive at three days. The Brier score, which penalises that error, is better for the estimator by 0.124 [0.064, 0.277], and the interval around the hand-set decay's calibration error, [0.016, 0.529], shows how strongly its value depends on the mix of hosts in the sample. The same coincidence explains the hand-set decay's low error at one day in autumn (0.047).

A simpler baseline was added after these results were known and is exploratory: for each hosting group, the share of URLs from the same 30-day window whose outcome at the horizon was already known at the origin and that were still alive at it (the recent average in Table 4). It uses no censored rows and no survival curve. In the spring replay, and in the autumn replay up to ten days, its Brier score is within 0.002 of the estimator's at every horizon. At 15 days in autumn it fails, with a calibration error of 0.479. At the origins of 12 and 19 October only 52 and 75 platform-hosted URLs were old enough to have a 15-day outcome, all of them listed before the influx, and their alive shares of 0.17 and 0.08 described the earlier population, whereas the estimator, which also learns from the young URLs still online, already gave 0.44 and 0.92; from 26 October the two agree. The estimator's Brier score at that horizon is better by 0.351, with a host-clustered interval of [$-$0.003, 0.484] that just includes zero because one platform host carries most of those URLs. Most of the estimator's advantage over the hand-set decay therefore comes from refitting on recent outcomes per hosting group, which the recent average also does, and the survival curve adds a faster response when a new population arrives.

The estimator's refusals and its drift flag are part of the result. It refuses when it lacks support. The platform stratum had too few URLs in the window until the second week of October, so the 76,185 predictions for the first burst of platform-hosted URLs were refused and are not in Table 4; the estimator is blind in the first week of a new population and records that it is. The drift flag was silent at all 39 origin-horizon pairs of the spring replay and fired at 4 of 39 in the autumn replay, all at the origin of 2 November, where the estimator over-predicted survival (for example 0.79 predicted against 0.58 observed at seven days). Figure 5 shows the gap behind each flag: in both replays it stays inside the tolerance band for every earlier origin, within 0.09 of zero, and leaves the band only at that last autumn origin. The cause of that shift is not diagnosed, and one flagged origin does not establish the flag's detection rate.

\begin{figure}[t]
\centering
\includegraphics[width=\columnwidth]{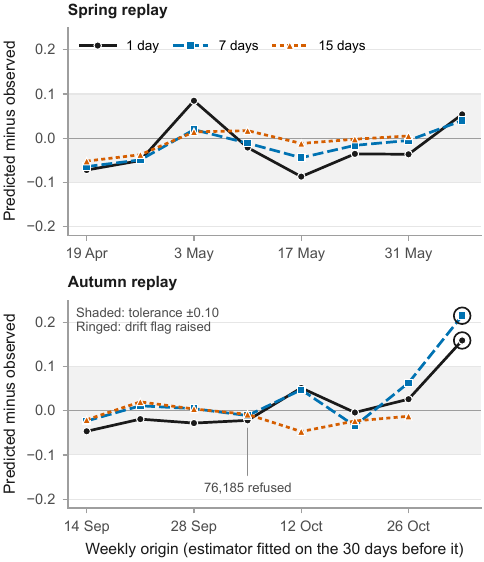}
\caption{Gap between the estimator's mean prediction and the observed alive share at each weekly origin of the two replays (retrospective), at three of the five horizons. A flag is raised when a gap leaves ±0.10. The four autumn flags fall at 2 November, at 1, 3, 7 and 10 days; the 3- and 10-day gaps are not drawn, and the 15-day gap has no outcomes at that origin. The 76,185 predictions refused at 5 October are not scored.}
\end{figure}

\subsection{Frozen predictions scored on later outcomes (prospective)}

Between 12 and 21 November 2026 ten daily dumps were each fitted and frozen as described in section 4.6. Each estimator uses no data later than its dump and predicts only URLs listed after it, and each was frozen before any of those URLs had a known outcome. The first was written to the ledger 9.2 hours after its dump, after its curves had been fitted and quoted; the others within an hour. The predictions were scored on the dump of 21 November, the first at which the seven-day horizon held the 500 URLs that the parameter file requires; at 10 and 15 days no URL yet had a known outcome. No prediction was refused, and every estimator re-derived from its snapshot matched the fingerprint in the ledger. The baselines are the hand-set decay and the same estimator refitted without strata.

\begin{table}[t]
\centering\footnotesize\setlength{\tabcolsep}{4pt}
\caption{Prospective scores: mean predicted share alive (ECE in brackets) against the observed share. The row marked $^\dagger$ is exploratory.}
\begin{tabular}{@{}lccc@{}}
\toprule
 & \textbf{1 d} & \textbf{3 d} & \textbf{7 d} \\
\midrule
URLs & 6,952 & 4,832 & 1,196 \\
Hosts & 1,900 & 1,481 & 497 \\
Observed alive & 0.626 & 0.482 & 0.311 \\
Stratified estimator & 0.619 (0.060) & 0.445 (0.108) & 0.321 (0.076) \\
Hand-set decay & 0.796 (0.170) & 0.763 (0.281) & 0.600 (0.289) \\
Refit without strata & 0.892 (0.266) & 0.859 (0.377) & 0.812 (0.501) \\
Recent average per group$^\dagger$ & 0.617 (0.063) & 0.440 (0.100) & 0.296 (0.084) \\
\bottomrule
\end{tabular}
\end{table}

The estimator's mean prediction stays within 0.04 of the observed alive rate at all three horizons, so the drift flag did not fire. Its Brier score is better than the hand-set decay's by 0.096 [0.038, 0.172], 0.159 [0.036, 0.292] and 0.165 [0.093, 0.246] at one, three and seven days, and better than the unstratified refit's by 0.143 [0.064, 0.261], 0.226 [0.076, 0.402] and 0.341 [0.207, 0.495]; every interval excludes zero. The unstratified refit over-predicts survival at every horizon, by 0.27 to 0.50. The estimator's ranking is moderate (AUC 0.72 to 0.75), and Figure 6 shows why: its predictions fall into two clusters, one per stratum, and within a cluster the observed share varies. At one day, bins predicted at 41\% to 43\% alive were observed at 36\% to 61\%, and bins predicted at 97\% at 83\% to 100\%. Calibration holds on average over each stratum, not for every group of URLs inside it. The recent average per hosting group of section 6.5, added after this result was read and exploratory, scores within 0.002 of the estimator's Brier score at all three horizons, with intervals that include zero; no new population arrived during the run, which is the case where the two differ.

\begin{figure}[t]
\centering
\includegraphics[width=\columnwidth]{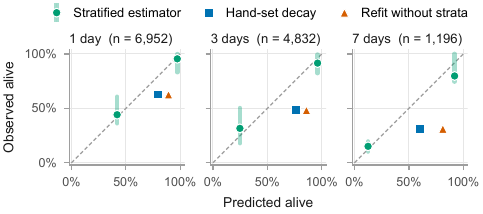}
\caption{Reliability of the prospective predictions at one, three and seven days. For the stratified estimator, each dot is one stratum's mean prediction against its observed alive share, and the bar spans the observed shares of that stratum's equal-frequency bins. The square and the triangle mark the overall mean of the hand-set decay and of the refit without strata. Points on the diagonal are calibrated.}
\end{figure}

The run is short: at seven days it covers the URLs added in its first 1.8 days, two cohorts, and at one day those added over about eight days. The period contains no population change of the kind described in section 6.4, so the result shows calibration under a stable hosting mix and says nothing about behaviour under change. The one- and three-day scores were inspected while the run was in progress; the seven-day horizon was read once.

The ledger was continued under the same rules until 24 November, when twelve estimators had been frozen, and the predictions were scored once more on that day's dump as a secondary analysis. At one and three days the estimator's Brier advantage over the hand-set decay was 0.097 [0.044, 0.175] and 0.162 [0.062, 0.315], with calibration errors of 0.046 and 0.073, in line with Table 5. At ten days, 978 URLs on 461 hosts from the first two cohorts had outcomes; the estimator predicted 0.210 alive against 0.232 observed (ECE 0.064 [0.029, 0.129]), and its Brier score was better than the hand-set decay's by 0.115 [0.055, 0.168] and better than the unstratified refit's by 0.425 [0.309, 0.533]. The seven-day horizon grew to 3,282 URLs on 1,210 hosts from five cohorts, and there the estimator under-predicted survival, at 0.277 against 0.333 observed, a gap inside the 0.10 drift tolerance but enough to raise its calibration error to 0.151 [0.052, 0.305] and lower its AUC to 0.66. Its Brier advantage over the unstratified refit held at 0.286 [0.083, 0.490], while the interval for its advantage over the hand-set decay, 0.123 [$-$0.023, 0.243], includes zero, so at seven days across five cohorts the gain over the hand-set curve is not established. In this scoring, too, the recent average per hosting group stays within 0.008 of the estimator's Brier score at every horizon, with intervals that include zero.

\subsection{What the framework emits}

Fitted on the dump of 12 November 2026, the estimator gives P(alive) of 0.412, 0.235, 0.122, 0.088 and 0.065 at 1, 3, 7, 10 and 15 days for URLs on ordinary hosts, and 0.974, 0.962, 0.919, 0.916 and 0.905 for URLs on code-hosting platforms. The exported expiry for a URL on an ordinary host is therefore 0.59 days after it was first seen. For a platform-hosted URL the curve never falls below 0.5 and no expiry is written. An expiry means ``more likely than not offline according to URLhaus's checker''; it does not mean that the URL is safe to remove from a blocklist or no longer malicious.

\section{Corroboration in open sources}

Confidence models reward indicators that several sources report. In the corpus of section 4.1 that is rare: of 106,464 indicators, only 33 (0.03\%) are reported by more than one independent source family: 15 by ESET and Unit 42, 8 by Botvrij and ESET, 8 by ESET and Volexity, and one each by two further pairs. They comprise 18 domains, 11 IP addresses and 4 SHA-256 hashes. At the level of reports, there are 176 relations between the 1,601 report clusters, and 15 of them join reports from different source families.

Most of the apparent corroboration is copying, and the independence rule of section 4.3 exists because two kinds of source repeat what others published. The first kind is the roll-up. All 30 events taken from one public MISP feed in the collection window were daily blocklist roll-ups, each holding between 25 and 12,675 indicators whose dates span months. Counted as independent reports, they raised the number of multi-source indicators to 348; of those, 315 were roll-up entries that also appear in one of three vendor posts, each dated before the roll-up that repeats it, and with roll-ups treated as sightings the count falls to 33. The second kind is the aggregator. One community indicator list cites a vendor report on 383 of the 3,380 lines of its hash file. Counted as an independent source, it added 33 relations between report clusters from different families, raising them from 15 to 48; with the list flagged as an aggregator the count returns to 15 and the multi-source indicator count stays at 33.

Without the independence rule, the corpus appears to hold ten times more corroborated indicators and three times more cross-source links than it does. Figure 7 sets the two corrections side by side: treating roll-ups as sightings removes nine in ten of the apparent multi-source indicators, and flagging the aggregator removes more than two in three of the cross-family relations. The direction of copying is inferred from dates and citations; individual entries were not traced to their origin.

\begin{figure}[t]
\centering
\includegraphics[width=\columnwidth]{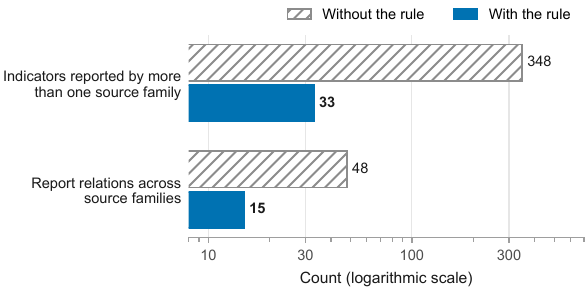}
\caption{Corroboration counts with and without the independence rule (logarithmic scale). Upper pair: indicators reported by more than one source family, with the roll-up events counted as reports (348) and as sightings (33). Lower pair: relations between report clusters from different families, with the community indicator list counted as an independent source (48) and flagged as an aggregator (15).}
\end{figure}

What remains is not independent confirmation either. The largest of the 15 cross-family relations joins two vendors' posts about the same malware takedown (8 shared indicators), an operation in which vendors shared data by design. Ten of the remaining 14 rest on one or two shared values, and some join reports about unrelated campaigns, pointing to shared infrastructure rather than a shared actor. An exact shared indicator is evidence that two reports touch the same resource; it is not evidence that two observers saw the same thing independently, and it carries no attribution. This is why SNUPI stores relations with their shared values and lets no relation carry an attribution from one report to another.

Community counts repeat the same pattern. In a probe that looked up 444 sampled indicators in AlienVault OTX once, most are present in at least one pulse (55 of 60 sampled URLhaus hosts, for example), with a median of 6 pulses per indicator. The URLhaus hosts, however, owe their pulses almost entirely to two accounts that republish feeds automatically, so a pulse count measures republication and not confirmation.

These observations are consistent with earlier measurements of low overlap between threat intelligence sources \cite{li2019,bouwman2020} and add an indicator-level check of whether the overlap that does exist is independent. For a scoring model the consequence is direct: in open sources the corroboration term is zero for nearly every indicator, and where it is not, it should be discounted unless independence can be shown.

\section{Beyond malware URLs: what free sources support}

The lifetime results rest on one property of URLhaus: it re-checks what it lists and publishes the outcome. For other indicator types, free sources were examined for a comparable outcome or at least an independent signal. Part of the evidence comes from a full re-check of 21,047 listed hostnames; the rest are \textbf{probes}, meaning small samples queried once, with 95\% Wilson intervals where a proportion is reported. Only third-party services were queried and no listed host was contacted. Table 6 summarises what each type supports.

\begin{table}[t]
\centering\footnotesize\setlength{\tabcolsep}{4pt}
\caption{What free sources support, by indicator type.}
\begin{tabularx}{\columnwidth}{@{}lYYY@{}}
\toprule
\textbf{Type} & \textbf{Lifetime outcome} & \textbf{Independent signal} & \textbf{Usable now} \\
\midrule
Malware URL & Re-checked; last-online time & -- & Calibrated decay, expiry \\
CVE & Not applicable & KEV, EPSS & Prioritisation \\
Domain & Registry, DNS (long horizon) & Filtering resolver & Takedown check \\
Hostname & Passive DNS bounds (long horizon) & None & No decay \\
IP address & None found & None found & No decay \\
File hash & None (does not expire) & Weak & None \\
\bottomrule
\end{tabularx}
\end{table}

\subsection{Vulnerabilities}

Of the 92 distinct CVE identifiers in the corpus, 62 are in CISA's Known Exploited Vulnerabilities catalogue and 90 have an EPSS score, with a median of 0.868 and 59 at or above 0.5. The sources that contribute CVEs publish exploited vulnerabilities, so the share is selected and the sample is small. Nevertheless, these two free lists turn a CVE indicator into something a consumer can rank by exploitability, which no other probe achieved for any type.

\subsection{Domains}

Five to eight months after listing, DNS was queried for every listed hostname and the registry (RDAP) for every registrable domain. Of the URLhaus hosts on ordinary registered domains, 90.7\% no longer exist in DNS (n = 7,445), against 14.5\% of hostnames that came from OTX (n = 5,384). A takedown-style registry status (hold, pending delete, redemption) is recorded for 1,156 of 2,980 URLhaus domains (38.8\%) and 288 of 5,029 OTX domains (5.7\%); two domains appear in both sources. The URLhaus figure is a lower bound, because several registries refuse automated queries; among the 2,042 domains with a registry record it is 56.6\%. The two signals agree: of the 1,444 domains in either source that are on hold or being deleted, 1,442 have no resolving host. A further 517 domains show an active registration while every host is gone, so DNS sees removals that the registry does not record.

Among the 2,034 URLhaus domains with a registration date before their first listing, the median age at that listing is 12.4 days and 55.9\% are younger than 30 days; the 939 domains without a date may differ, and 7 domains registered after their first listing are excluded. As a predictor of URL lifetime, domain age added nothing: it left the structure model's ranking unchanged within 0.01 AUC on both the development and the locked test split.

A public resolver that filters malicious names (Quad9) was compared with two that do not. Among listed names that still resolve on both unfiltered resolvers, the filtering resolver answered ``no such domain'' for 9.1\% [6.2\%, 13.1\%] of URLhaus hosts (25 of 275) and for none of 127 popular control names. For domains first seen in 2026 from other sources the share varies widely by source (Figure 8): 71.1\% [60.6\%, 79.7\%] for OTX (59 of 83), 11 of 15 for Volexity, 12 of 24 for ESET, 20.0\% [13.9\%, 27.9\%] for Unit 42 (25 of 125) and 1 of 101 for the public MISP feed. In Figure 8 the sources fall into three groups: the public MISP feed and the URLhaus hosts below 10\%, Unit 42 at 20\%, and ESET, OTX and Volexity at 50\% or more, where the intervals of the two smaller samples overlap that of OTX. Blocking is inferred, since the resolver gives the same answer for a blocked name and a non-existent one, and the resolver's own feed providers are not public, so this may be the same reports arriving by another route. It is the only free signal found in this study that separates sources on domains.

\begin{figure}[t]
\centering
\includegraphics[width=\columnwidth]{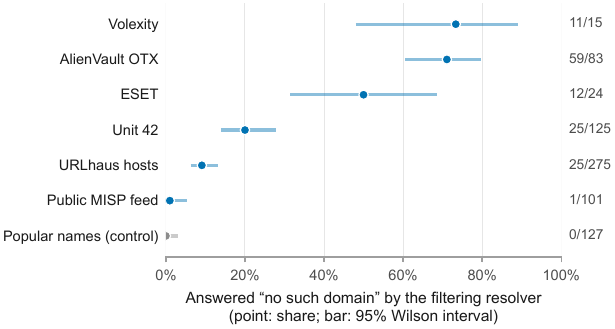}
\caption{Share of still-resolving names that the filtering resolver answered ``no such domain'', by source (probe, one run). A name counts only if both unfiltered resolvers answered for it. Points are shares and bars are 95\% Wilson intervals; the number of names is given on the right. Blocking is inferred from the answer, not observed.}
\end{figure}

Two free lists are useful for removing likely false positives, not for confirming indicators. Matching the listed hostnames against a top-million popularity list, with shared-service suffixes handled correctly, flags 380 hosts, all of them hosting, content delivery and tunnelling services. Matching the whole corpus against abuse.ch's published false-positive list finds 15 of 106,464 indicators (5 domains and 10 hashes), with notes such as ``not a botnet C2'' and ``uploaded by mistake''. Handling of shared-service suffixes matters: a match on the plain registrable domain returned 8,579 hosts, nearly all subdomains of one shared-suffix service.

ThreatFox, a sister feed of URLhaus, lists 22.0\% [18.6\%, 25.8\%] of sampled URLhaus hosts (110 of 500), almost all under one malware family label, and none of 100 sampled OTX domains. Its first-seen time is within one hour of URLhaus's for 108 of the 110. ThreatFox and URLhaus share an operator, so this supplies a family label and not a second observation.

\subsection{Hostname resolution over time}

Passive DNS could, in principle, give hostnames what URLhaus gives URLs: a time at which the name stopped resolving. The passive DNS history that OTX holds was pulled for 2,500 sampled hostnames under a protocol written before the pull; the study is exploratory. Each hostname that no longer resolves receives a lower bound (the last recorded resolution) and an upper bound (the first recorded non-resolution after it, or the DNS check of section 8.2) on when it stopped.

For URLhaus hosts on ordinary domains (739 usable hosts on 616 domains), the share still resolving is between 18.0\% and 59.3\% at seven days, between 14.6\% and 40.3\% at 30 days and between 13.0\% [10.6\%, 15.6\%] and 25.2\% [22.0\%, 28.5\%] at 90 days. The provider appears to resolve a name about once when it first sees it (the last recorded resolution is a median 0.97 days after listing), so the lower bound is weak and the first two weeks cannot be pinned down. A further 229 of the 1,000 sampled hosts never resolved when the provider looked and are excluded, so these shares describe hosts that resolved at least once. For hosts under shared-service suffixes the bounds at 90 days are 3.2\% and 42.4\%, too far apart to use.

A second question was whether a hostname outlives the URLs served from it. The median gap between the last recorded resolution and the end of the host's last URL is 0.92 days [0.86, 0.98] (n = 730), below the seven-day threshold set in advance, so this is not shown. Given how rarely the provider re-checks, the result says what was recorded, not that names end with their URLs.

Hostnames that came from OTX and not from URLhaus behave differently. Of 866 usable hosts, 85.3\% still resolve, between 91.2\% and 94.8\% at 90 days, and the provider had been resolving them for a median of 880 days before they were listed. These are established names, and whether they are compromised, long-running or benign cannot be read from DNS.

A sizeable minority of listed hostnames keep resolving for months, so ``still resolves'' cannot stand in for ``still malicious'' and cannot serve as the event to which a hostname decay is fitted. Free passive DNS bounds resolution only at long horizons, which is not sufficient to calibrate a decay curve.

\subsection{IP addresses and file hashes}

For IP addresses, neither an outcome nor independent support was found in any free source. ThreatFox holds 2 of 100 sampled addresses. Of the 3,956 IP indicators in the corpus, 125 (3.2\%) fall inside a netblock on Spamhaus DROP, which lists blocks and not addresses; two further public IP blocklists hold 0 and 1. Most of the corpus's addresses are years old while the lists are current, so low overlap is expected and says little about those addresses.

A file hash does not expire in the way a URL does, and SNUPI does not decay hashes. The open question for hashes is confirmation, and free services provide little. A public hash-lookup service knew 12 of about 280 sampled SHA-256 values, every one through a single malware-sharing repository. MalwareBazaar held 3 of 72 hashes sampled from six other sources. A public YARA-scanning service matched 19 of 133, mostly on generic rules. None of these separates a well-founded hash from a poor one.

\subsection{Summary}

Free sources support a calibrated lifetime for one indicator type, malware URLs, because one operator re-checks and publishes outcomes. For CVEs they support prioritisation; for domains, a long-horizon takedown check and benign filters; for hostnames, IP addresses and hashes, nothing exists on which a decay could be calibrated. SNUPI therefore labels the decay of those types as a convention (section 4.5) and does not present it as measured.

\section{Limitations and constraints}

Lifetimes are measured on one source and one indicator type. ``Alive'' means that URLhaus's checker saw the URL respond; it is not a statement about takedown or continued maliciousness. The dump retains offline URLs for 90 days, which bounds each cohort and the horizons that can be studied. The dump records when a URL was last seen online but not when it was first found offline, so in the replay of section 6.5 a small look-ahead cannot be excluded.

Two results are locked: the hand-set decay's failure on the test period and the failure of spring-fitted predictors on the autumn cohort. The fitted-form and recipe comparisons (section 6.3), the per-stratum fit and the explanation of the population change (section 6.4) were designed after those results were known and are exploratory, as is the recent-average baseline of sections 6.5 and 6.6. The estimator's replay evidence is retrospective, and its strata were chosen after inspecting autumn data, so only the spring replay constitutes a clean test; there, stratifying adds nothing measurable and the gain comes from refitting. The window length (30 days), the minimum stratum size (500) and the drift tolerance (0.10) were set by hand before evaluation and were not tuned. The prospective result (section 6.6) covers about eight days of newly listed URLs and reaches the seven-day horizon; its secondary extension reaches ten days on URLs listed over 1.6 days, and over five cohorts the seven-day advantage over the hand-set decay is not significant. Both fall in a period without a change in the hosting mix.

The estimator refuses in the first week of a new population, which is exactly when a consumer most needs an answer; in the autumn replay that was 76,185 predictions. The drift flag fired at one origin and its detection rate is unknown. The four platform hosts that define the strata are a fixed list, and a new long-lived hosting population on other platforms would not be separated until the list is revised.

The bootstrap resamples hosts, which accounts for dependence within a host but not within a reporter; one reporter contributes most of the recent URLs. Where a single platform host carries most rows, paired intervals are wide. The estimator gives a population curve per stratum; it is not a per-URL model and carries no per-URL uncertainty.

The confidence score's weights are set by hand and the score is not evaluated. The decay applied to indicators other than URLhaus URLs is a convention and is labelled as such. Report clustering is not validated against ground truth, and no real attribution conflict has been observed, so the conflict rule is untested in practice. The optional technique-similarity advice received input for only 21 indicators and is not evaluated.

First-seen dates differ in meaning between sources; for one vendor repository 78\% are commit dates. Signature-Base indicators carry no date and are not decayed. The OTX portion of the corpus is a one-week sample. The registry re-check could not reach about a third of URLhaus domains.

Section 8, apart from the DNS and registry re-check, rests on small samples queried once from a single network. Blocking by the filtering resolver is inferred, the independence of its feed is unknown, and the passive DNS study depends on one provider whose re-check schedule is not documented.

The framework draws only on sources that are free to obtain. This keeps it reproducible by anyone, and it is also the reason sections 7 and 8 end where they do: sightings from sensors, commercial passive DNS and multi-engine scan histories are the kinds of data that could supply outcomes for other indicator types, and they are not free.

\section{Improvements, impact and use}

\subsection{Improvements}

The prospective run of section 6.6 is short and stops at the ten-day horizon. Run under the same rules for longer, the ledger would reach the 15- and 30-day horizons, settle whether the seven-day advantage over the hand-set decay holds across more cohorts and, in time, include a change in the hosting mix of the kind seen in section 6.4; that is the case the drift flag exists to catch and the one test of it that a replay cannot replace.

SNUPI writes an expiry where P(alive) falls below one half, a threshold that is a convention. The cost model of Tostes et al. \cite{tostes2023} chooses a time-to-live from the ratio between the cost of monitoring an indicator and the cost of missing a hit, and it needs a survival curve as input. Feeding the estimator's curve into that model would replace the fixed threshold with an expiry tuned to the consumer's own costs, and could give platform-hosted URLs, for which the curve never crosses one half, an expiry as well.

The estimator is silent in the first week of a new population. A provisional curve with explicit uncertainty, tightened as outcomes arrive, would shorten that gap. Separately, the strata are a fixed list of hosts; a data-driven rule for detecting when a new long-lived population has appeared would remove the dependence on that list.

The method applies to any indicator type for which an outcome is observed. Section 8 shows that free sources do not yet provide one for hostnames, IP addresses or file hashes. Two routes remain open: a source that re-checks what it lists, as URLhaus does, or a consumer's own sightings, to which the evaluation method applies unchanged.

The confidence score needs an outcome to be tested against, and section 7 implies that its corroboration term will rarely be active in open sources. Report clustering needs a labelled set of related and unrelated reports.

\subsection{Impact on threat intelligence practice and feeds}

Indicator decay in threat intelligence is currently a configuration choice: a platform ships a curve, an operator sets its constants, and nothing in the workflow asks whether the resulting score matches what actually happens to the indicators. The central change this paper proposes is to treat decay as a forecast. A decay score is read as the probability that an indicator is still live at its age, tested for calibration against outcomes it was not fitted to, and replaced when it stops matching them. Under that reading the question a platform answers changes from ``which constants are configured'' to ``how well calibrated was the curve last week, and on which population''; and the answer can be checked by anyone who holds the outcomes.

The results show why this matters for current approaches. A curve in MISP's form with constants chosen without outcome data scored 0.60 at seven days when fewer than one URL in ten was alive (section 6.2); a curve fitted once was overturned within five months by a change in hosting (section 6.4); and a published fitting recipe that discards still-live indicators is biased towards short lifetimes by construction (section 6.3). None of these failures is visible from inside a platform that does not score its own decay. The maintenance loop of section 4 (a curve refitted on a trailing window, separate curves for populations that behave differently, a refusal where data are missing and a drift flag when predictions and outcomes part) is the alternative, and it held its calibration in replays and, at most horizons, with predictions frozen in advance (sections 6.5 and 6.6). If decay models were distributed with their fit date, the population they were fitted on and their calibration on later data, as the estimator here is, a consumer could compare two decay models the way two forecasts are compared, and a stale model would show as stale.

For feeds, the paper suggests that outcome data are part of a feed's value. URLhaus supports a calibrated decay only because it re-checks what it lists and publishes when each URL was last seen online; for the other indicator types examined in section 8 no free source does the equivalent, and for those types no decay can be calibrated at all. A feed that recorded when an indicator was found offline, and not only when it was last seen online, would remove the look-ahead that section 9 cannot exclude, and a feed that marked whether an entry is its own observation or a copy of another publication would let consumers apply an independence rule without inferring it from dates. Section 7 shows what is at stake in the second point: without such a rule, ten times more indicators appear corroborated than are, so confidence models that reward corroboration mostly reward redistribution.

These are consequences that follow from the evidence for one indicator type from one source. Whether the same maintenance loop is needed, and works, for other types depends on outcome data that free sources do not yet provide (section 8).

\subsection{Use in production and investigative settings}

In production, the method changes how long an indicator is kept and on what grounds. A fixed curve applies one lifetime to every URL; the stratified estimator gives each URL the probability of being alive at its age for its stratum, and the exported expiry follows from that probability. With the estimator fitted on 12 November 2026, a URL on an ordinary host has P(alive) of 0.412 at one day and 0.122 at seven, and its expiry falls 0.59 days after first sight, whereas the hand-set curve still scores 0.60 at seven days. A URL on a code-hosting platform has P(alive) of 0.919 at seven days and 0.905 at fifteen, and no expiry is written, whereas the hand-set curve scores zero from fourteen days on. A blocklist driven by the fixed curve therefore keeps most ordinary URLs for days after they have gone offline and drops platform-hosted URLs while nine in ten are still online, while the estimator's expiries follow the observed survival of each stratum (sections 6.5 and 6.6). The expiry is calibrated, so an operator can also set the retirement point by cost instead of at one half, as section 10.1 describes. Three outputs of the method govern how far the expiry can be automated: the decay basis separates a measured curve from a convention, a refusal marks the first week of a new population as unmeasured, and the drift flag marks the point after which exported expiries should not be relied on, which turns the silent failure of a fixed curve into an event that can pause automatic retirement. The prospective ledger gives the same deployment an audit trail: each day's estimator is fingerprinted and frozen, so its expiries can be scored once their outcomes are known. During the prospective run the daily download, refit and scoring ran unattended as a scheduled task on one workstation.

In an investigation, the probability of being alive is a triage signal. An analyst working from an alert on a URLhaus URL can read, from its stratum and age, how likely the infrastructure is to be still online according to URLhaus's checker, and so whether blocking, collection or a takedown request is still worth the effort. The strata carry a practical hint as well: in the autumn data URLs on code-hosting platforms stayed online at rates above 90\% for two weeks (Figure 4), so for that population the platform's removal of the content, which a report to the platform can prompt, matters more than how long a blocklist keeps the entry. The independence rule changes what an analyst may conclude from agreement between sources: an indicator published by one vendor and repeated in a daily roll-up is one observation, and a relation between two reports rests on the exact values listed with it, which keeps a thin link from being read as confirmation or attribution. None of these uses has been evaluated in an operational setting, and ``alive'' remains URLhaus's observation and not a statement that the URL is still malicious (section 9).

\subsection{Use in research}

The evaluation method gives decay models a common test. Any proposed decay, whether per indicator type, per actor or per source, can be scored on the same public dumps with the same metrics and the same split in time, and compared with a base rate; the frozen inputs, their hashes, the parameter file and the code are part of the framework. The prospective protocol is reusable on its own: an append-only ledger of fingerprinted estimators, frozen before their outcomes exist and scored under rules declared in advance, turns any lifetime model into a forecast that others can audit. The evidence labels of section 2 are a reporting practice that transfers to other measurement studies in threat intelligence. The corroboration results add a caution for studies that count sources: without an independence rule, a count of sources mostly counts copies. Finally, the method applies unchanged wherever an outcome is observed, so a consumer's own sightings, or a second source that re-checks what it lists, would extend it to indicator types for which free sources offer no outcome today.

\section{Conclusion}

A decay score is a forecast, and it can be tested as one. Doing so on public data for malware URLs shows that a hand-set curve fails badly, that the standard functional form is adequate within a period once it is fitted to outcomes that include still-live indicators, and that no fixed curve remains valid when the population changes, as it did within five months when malware distribution shifted to code-hosting platforms. What holds up is a procedure and not a fixed set of constants: estimate the curve from recent outcomes, separate populations that behave differently, decline to answer without data, and watch for drift. Frozen in advance and scored on URLs listed afterwards, that procedure stayed calibrated at one, three and ten days; at seven days, once more cohorts were scored, its calibration error rose to 0.15 and its advantage over the hand-set curve was no longer significant. A plain average of recent outcomes per hosting group does nearly as well, which places the value in the procedure rather than in the estimator, with the survival curve adding a faster response when a new population arrives. SNUPI implements that procedure inside an open pipeline that keeps the evidence for every statement it makes, from the source of an indicator to the expiry it exports.

The same evidence trail shows where the approach stops today. Independent corroboration is almost absent from open sources, and for hostnames, IP addresses and file hashes, free sources offer no outcome against which a decay could be calibrated. For those types the framework labels its decay as a convention, and the evaluation method stands ready for the day an outcome source exists. For threat intelligence more broadly, the results argue that a decay curve should be distributed and judged as a dated, tested forecast, and that a feed which publishes outcomes and marks copied entries makes both that forecast and any count of corroborating sources independently checkable.

\section*{Reproducibility}

The framework comprises the code, 186 unit tests, a parameter file and the SHA-256 hashes of every frozen input. The code, the frozen URLhaus dumps (which can no longer be downloaded from the source), the append-only prediction ledger with every frozen estimator, and all result files are available at \url{https://github.com/ishwardeepp/SNUPI}, with the code under the MIT license and the data under CC0. All sources are free; two require a free account key, which is not included. The locked stages and the prospective scores reproduce exactly from the frozen inputs.

\end{document}